\documentclass[aps,pra,reprint,superscriptaddress,floatfix]{revtex4-2}

\usepackage{amsmath,amssymb,bm}
\usepackage{graphicx}
\usepackage{microtype}
\usepackage{xcolor}

\begin{document}

\title{Spatially linear non-Hermitian modulation drives far-field temporal pulse bifurcation}

\author{Yi Ding}
\email{yding2021@swjtu.edu.cn}
\affiliation{School of Physical Science and Technology, Southwest Jiaotong University, Chengdu 610031, China}

\date{\today}

\begin{abstract}
We advance a general theory for temporal pulse bifurcation within the first-order Born approximation by exploiting a momentum-space operator structure implicit in spatially linear non-Hermitian modulation of an arbitrary background scattering potential. We show that this modulation induces a background-independent, second-order differential operator acting on the 6D spatial Fourier transform of the unmodulated potential correlation. Its mean- and difference-momentum components can reshape the difference-frequency response and thereby drive a stationary-point bifurcation of the far-field temporal intensity. For incident pulses whose two-frequency spectral density factorizes into a mean-frequency spectrum and a Gaussian difference-frequency factor, scattered by media with a Gaussian-enveloped Schell-model potential correlation, the temporal bifurcation is governed by a reshaping fraction $\Pi$ and occurs at the threshold $\Pi_c=1/3$. This threshold also holds in the fully coherent, deterministic-scatterer limit. We further find that reversing the modulation direction at fixed strength can switch the scattered pulse between single- and double-peaked profiles. Finally, a double-Gaussian potential demonstrates that both temporal bifurcation and this direction-controlled switching persist beyond backgrounds whose correlation Fourier transform separates in mean and difference momenta. Our theory is equally applicable to radiation from optical, acoustic, and other scalar sources, revealing a common mechanism for temporal pulse bifurcation.
\end{abstract}

\maketitle

\section{Introduction}
Pulse shaping \cite{Weiner2011} is central to coherent quantum control \cite{Bayer2024,Richter2024}, optical waveform generation and synthesis \cite{Cohen2024,Cirmi2023}, and the production of controllable attosecond pulse pairs and trains \cite{Robles2025}. Wave scattering provides an intrinsic physical mechanism for pulse reshaping, including splitting a single pulse into temporally separated peaks. In turbid media, particulate suspensions, and seawater, experiments \cite{Yoo1990,Podgaetsky2000,Calba2008,Masloboev2011} and Monte Carlo simulations \cite{Calba2008,Krekov2010,Luchinin2016} have shown that multiple scattering can produce bimodal temporal profiles when multiply scattered photons traverse longer paths and arrive later than ballistic or low-order scattered ones. Conversely, Monte Carlo simulations of multiple scattering by lower-index air bubbles in water demonstrate that photons refracted through the bubbles can emerge ahead of ballistic ones, yielding a double- or multipeaked temporal profile \cite{Chaussonnet2022}.

Pulse splitting can also occur within the first-order Born approximation, which retains only single scattering. In this regime, previous studies examined scattering-induced changes in pulse duration and temporal coherence \cite{Ding2011,Ding2012Sphere} and in polarization \cite{Ding2012}, as well as the angular distribution of the far-field temporal intensity \cite{Wang2020}. For scattering by a sphere with semisoft boundaries, an initial study found that a partially coherent pulse can split into two temporal parts at some critical scattering angles \cite{Wang2015Semisoft}, while a later study of multi-Gaussian Schell-model pulses reported double- and triple-peaked profiles for suitable choices of boundary softness, sphere size, scattering angle, pulse duration, and temporal coherence \cite{Wang2016MGS}. These findings, however, are restricted to the semisoft-sphere model. A general physical mechanism and theory of temporal pulse bifurcation in single scattering remains lacking.

A key clue emerges from recent studies of weak scattering by parity-time ($\mathcal{PT}$)-symmetric media. A Gaussian scattering potential incorporating the spatially linear factor $1+i\boldsymbol{\gamma}\cdot\mathbf{r}'$, with real $\boldsymbol{\gamma}$, was shown to induce asymmetric spectral splitting \cite{Pinto2020}. Similarly, a Gaussian Schell-model potential correlation carrying $1+i\boldsymbol{\gamma}\cdot\mathbf{r}'$ at one point and its complex conjugate at the other was found to produce spatial splitting in far-field intensity correlations \cite{Yue2025IC}. Although this linear modulation was introduced in specific $\mathcal{PT}$-symmetric models, its underlying momentum-space operator structure does not depend on $\mathcal{PT}$ symmetry or on the form of the background potential.

Here, by exploiting this operator structure, we develop a general theory of temporal pulse bifurcation. We show that imposing this non-Hermitian modulation on an arbitrary scattering potential induces a background-independent, second-order differential operator that acts on the 6D spatial Fourier transform of the unmodulated potential correlation. Decomposing this operator into mean- and difference-momentum derivatives reveals how it reshapes the difference-frequency response to drive a stationary-point bifurcation of the far-field temporal intensity. In the Gaussian-quadratic class defined below, the bifurcation is governed by a reshaping fraction $\Pi$ with critical threshold $\Pi_c=1/3$---a result that survives in the fully coherent, deterministic-scatterer limit---and the peak count can be switched between one and two by reversing $\boldsymbol{\gamma}$ at fixed strength. A double-Gaussian potential demonstrates that both bifurcation and directional switching persist when the background correlation transform couples mean and difference momenta. While we express our theory in scattering terms, it applies equally to radiation from optical, acoustic, and other scalar sources, where the modulation acts on the source distribution.

\section{Physical model}
Consider a spectrally partially coherent plane-wave pulse propagating along the real unit vector $\mathbf{s}_0$ and incident on a random medium occupying a volume $V$. At a point $\mathbf{r}$, the random spectral amplitude of the incident pulse (in the analytic signal representation, $\omega > 0$) is $U^{(i)}(\mathbf{r}, \omega) = U_0(\omega)\exp[ik\mathbf{s}_0\cdot\mathbf{r}]$, where $k = \omega/c$ and $c$ is the speed of light in vacuum. For two points $\mathbf{r}_1', \mathbf{r}_2' \in V$, averaging over pulse realizations yields the incident two-frequency cross-spectral density $\langle U^{(i)*}(\mathbf{r}_1', \omega_1) U^{(i)}(\mathbf{r}_2', \omega_2) \rangle = w^{(i)}(\omega_1, \omega_2) \exp[i\mathbf{s}_0\cdot(k_2\mathbf{r}_2' - k_1\mathbf{r}_1')]$, where $k_j = \omega_j/c$ and $w^{(i)}(\omega_1, \omega_2) = \langle U_0^*(\omega_1) U_0(\omega_2) \rangle$ is the two-frequency spectral density of the incident pulse at the origin \cite{Paakkonen2002,Lajunen2005,Ding2017Phase,Koivurova2024}. 

The medium is modeled as a linear, time-invariant weak scatterer with scattering potential $F(\mathbf{r}^{\prime}, \omega)$ \cite{Mandel1995,BornWolf1999,Wolf2007} whose fluctuations are statistically independent of those of the incident pulse. Within the first-order Born approximation, the two-frequency spectral density of the scattered field at a far-zone observation point $r\mathbf{s}$ takes the form  \cite{Wolf2007,Ding2011}
\begin{equation}
\begin{aligned}
W^{(s)}(\omega_1,\omega_2)={}&
\frac{\exp[i(k_2-k_1)r]}{r^2}w^{(i)}(\omega_1,\omega_2)
\\ &\times\widetilde C_{F}(-\mathbf{K}_1,\mathbf{K}_2,\omega_1,\omega_2),
\end{aligned}
\label{scattered_csd}
\end{equation}
where the unit vector $\mathbf{s}$ denotes the observation direction, $\mathbf{K}_j = k_j(\mathbf{s} - \mathbf{s}_0)$ are the momentum transfer vectors, and
\begin{align}\label{operator_k12}
\widetilde C_{F}(-\mathbf{K}_1,\mathbf{K}_2,\omega_{1},\omega_{2})&=
\iint_V d^3r_1^{\prime}d^3r_2^{\prime}C_{F}(\mathbf{r}_1^{\prime},\mathbf{r}_2^{\prime},\omega_{1},\omega_{2}) \notag \\ 
&\times \exp\Big[{-i(\mathbf{K}_2\cdot\mathbf{r}_2^{\prime}-\mathbf{K}_1\cdot\mathbf{r}_1^{\prime})}\Big]
\end{align}
is the 6D spatial Fourier transform of the potential correlation $C_F(\mathbf{r}_1', \mathbf{r}_2', \omega_1, \omega_2) = \langle F^*(\mathbf{r}_1', \omega_1) F(\mathbf{r}_2', \omega_2) \rangle_m$, with $\langle\cdots\rangle_m$ denoting the ensemble average over medium realizations \cite{Wolf2007}.

\section{General theory}
Let $F_B(\mathbf{r}', \omega)$ be the scattering potential of an arbitrary background medium and $C_B(\mathbf{r}_1', \mathbf{r}_2', \omega_1, \omega_2)$ its
nonnegative-definite correlation \cite{Gori2007}. We impose the spatially linear non-Hermitian modulation $a(\mathbf r')=1+i\boldsymbol\gamma\cdot\mathbf r'$ on each background realization, so $F_\gamma(\mathbf r',\omega)=F_B(\mathbf r',\omega)a(\mathbf r')$ \cite{ref}. Here $\boldsymbol{\gamma}$ is a real, frequency-independent modulation-gradient vector with dimensions of inverse length. The potential correlation in Eq. \eqref{operator_k12} then reads
\begin{equation}
C_\gamma(\mathbf{r}_1^{\prime},\mathbf{r}_2^{\prime},\omega_1,\omega_2)=a^{*}(\mathbf{r}_1^{\prime})C_B(\mathbf{r}_1^{\prime},\mathbf{r}_2^{\prime},\omega_1,\omega_2)a(\mathbf{r}_2^{\prime}).
\label{modulatedcorr}
\end{equation}
It is to be noted that multiplying the background correlation by $a^{*}(\mathbf{r}_1^{\prime})a(\mathbf{r}_2^{\prime})$ constitutes a congruence transformation that preserves its nonnegative definiteness. 

Substituting Eq. \eqref{modulatedcorr} into Eq. \eqref{operator_k12} converts the spatial factors $-i\boldsymbol{\gamma}\cdot\mathbf{r}_1'$ and $+i\boldsymbol{\gamma}\cdot\mathbf{r}_2'$ into the momentum-space derivatives $-\boldsymbol{\gamma}\cdot\nabla_{\mathbf{K}_1}$ and $-\boldsymbol{\gamma}\cdot\nabla_{\mathbf{K}_2}$, respectively. We define the mean and difference momentum transfer vectors $\mathbf{K}_S = (\mathbf{K}_1 + \mathbf{K}_2)/2$ and $\mathbf{K}_D = \mathbf{K}_1 - \mathbf{K}_2$, with $D_S = \boldsymbol{\gamma}\cdot\nabla_{\mathbf{K}_S}$ and $D_D = \boldsymbol{\gamma}\cdot\nabla_{\mathbf{K}_D}$. The chain rule yields $\nabla_{\mathbf{K}_1} = \frac{1}{2}\nabla_{\mathbf{K}_S} + \nabla_{\mathbf{K}_D}$ and $\nabla_{\mathbf{K}_2} = \frac{1}{2}\nabla_{\mathbf{K}_S} - \nabla_{\mathbf{K}_D}$. Using the commutativity of $D_S$ and $D_D$ and writing $\widetilde{C}_n(-\mathbf{K}_S - \mathbf{K}_D/2, \mathbf{K}_S - \mathbf{K}_D/2, \omega_1, \omega_2)$ compactly as $\widetilde{C}_n(\mathbf{K}_S, \mathbf{K}_D, \omega_1, \omega_2)$ ($n = \gamma, B$), we obtain
\begin{equation}
\begin{aligned}
&\widetilde C_\gamma(\mathbf K_S,\mathbf K_D,\omega_1,\omega_2)\\
&=\left(1-D_S-D_D^2+\frac14D_S^2\right)
\widetilde C_B(\mathbf K_S,\mathbf K_D,\omega_1,\omega_2).
\end{aligned}
\label{operator}
\end{equation}
This second-order differential operator is independent of the functional form of $\widetilde C_B$. 

We next introduce the mean and difference frequencies $p=(\omega_1+\omega_2)/2$ and $\nu=\omega_1-\omega_2$, along with the dimensionless scattering vector $\mathbf d=\mathbf s-\mathbf s_0$, so that
\begin{equation}
\mathbf K_S=\frac{p}{c}\mathbf d,
\qquad
\mathbf K_D=\frac{\nu}{c}\mathbf d.
\label{map}
\end{equation}

The transformation from $(\omega_1, \omega_2)$ to $(p, \nu)$ has unit absolute Jacobian, and the positive-frequency condition $\omega_1, \omega_2 > 0$ restricts the integration domain to $p > \vert{}\nu\vert{}/2$. In the analytic signal representation, the far-field temporal intensity is $I(t) = \iint_0^\infty d\omega_1 d\omega_2\, W^{(s)}(\omega_1, \omega_2) \exp[i(\omega_1 - \omega_2)t]$. We substitute Eqs. \eqref{operator} and \eqref{map} into Eq. \eqref{scattered_csd}, factor out $r^{-2} e^{-i\nu r/c}$, and integrate over $p$ to define the difference-frequency response
\begin{align}
\label{response}
\mathcal R(\nu)
={}&\int_{|\nu|/2}^{\infty}dp\,w^{(i)}(p,\nu)\widetilde C_\gamma\left(
\frac{p}{c}\mathbf d,
\frac{\nu}{c}\mathbf d,
p,\nu
\right),
\end{align}
where $w^{(i)}$ and $\tilde{C}_\gamma$ are written in terms of $(p, \nu)$ and the momentum derivatives in Eq. \eqref{operator} are evaluated prior to imposing Eq. \eqref{map}. The far-field temporal intensity then follows from
\begin{equation}
I(\tau)=\frac{1}{r^2} \int_{-\infty}^{\infty} d\nu\,\mathcal R(\nu)\exp[{i\nu\tau}], \quad \tau=t-\frac{r}{c}.
\label{temporalresponse}
\end{equation}

Equations \eqref{operator}--\eqref{temporalresponse} expose the bifurcation mechanism. For a fixed dimensionless scattering vector \(\mathbf d\), the difference momentum \(\mathbf K_D=(\nu/c)\mathbf d\) varies linearly with the difference frequency, so the $-D_D^2$ term can directly reshape the $\nu$ dependence of the integrand in Eq. \eqref{response}. When $\widetilde{C}_B$ is nonseparable in $\mathbf{K}_S$ and $\mathbf{K}_D$, the mean-momentum derivatives $-D_S + \frac{1}{4} D_S^2$ can also alter the $\mathbf{K}_D$ dependence of the transform. After integration over the mean frequency $p$, these modifications enter the difference-frequency response $\mathcal{R}(\nu)$, whose Fourier transform yields $I(\tau)$. A temporal bifurcation occurs whenever this reshaping changes the number or type of stationary points of $I(\tau)$.

\section{Two examples}
We illustrate this framework with two examples. For simplicity, we assume that the incident pulse is sufficiently narrowband around its carrier frequency $\omega_0$ and well away from medium resonances, so that both the frequency prefactor and the medium susceptibility vary negligibly across the effective pulse bandwidth. This allows the quasimonochromatic approximation $F_B(\mathbf{r}', \omega) \simeq F_B(\mathbf{r}', \omega_0)$ \cite{Mandel1995,Wolf1989}, and hence \(C_B(\mathbf r_1^{\prime},\mathbf r_2^{\prime},\omega_1,\omega_2)\simeq C_B(\mathbf r_1^{\prime},\mathbf r_2^{\prime},\omega_0,\omega_0)\equiv C_B(\mathbf r_1^{\prime},\mathbf r_2^{\prime},\omega_0)\).

\subsection{Gaussian-quadratic bifurcation class}
We first consider the background correlation
\begin{equation}
C_B(\mathbf{r}_1^{\prime},\mathbf{r}_2^{\prime},\omega_0)=C_0
 \exp\bigg[{-\frac{|\mathbf{r}_1^{{\prime}}|^2+|\mathbf{r}_2^{\prime}|^2}{8\sigma_R^2}}\bigg]\mu_{F}(\mathbf{r}_1^{\prime}-\mathbf{r}_2^{\prime}),
\label{class}
\end{equation}
where \(C_0>0\), \(\sigma_R\) is the effective width of the strength of the scattering potential, and \(\mu_F\) is the normalized correlation coefficient of the scattering potential. Examples of \(\mu_F\) include Gaussian, multi-Gaussian, and fractional multi-Gaussian correlations \cite{Yue2025IC,Ding2025,SahinKorotkova2012,LiKorotkova2017}, complex-valued $\mathcal{PT}$-symmetric correlations \cite{Korotkova2021}, and normalized Whittle-Matérn correlations, including the exponential case \cite{Rogers2009}.

Substituting Eq. \eqref{class} into Eq. \eqref{operator_k12} and extending the spatial integrals to all space yields
\begin{equation}
\widetilde C_B(\mathbf{K}_S,\mathbf{K}_D,\omega_{0})
=\mathcal N \exp\big[{-\sigma_R^2\mathbf{K}_D^2}\big]H(\mathbf{K}_S),
\label{factor}
\end{equation}
where $H(\mathbf K_S)=\int_{-\infty}^{\infty}d^3\rho\,\mu_{F}(\bm{\rho})\exp\left[-\frac{\bm{\rho}^2}{16\sigma_R^2}+i\mathbf K_S\cdot\bm{\rho}\right]$,  
with $\bm{\rho}=\mathbf{r}_1^{\prime}-\mathbf{r}_2^{\prime}$, and $\mathcal N=C_0(4\pi\sigma_R^2)^{3/2}$. Because \(\mu_F\) and the Gaussian factor are nonnegative definite, their product is also nonnegative definite, giving \(H(\mathbf K_S)\geq0\) by Bochner's theorem. From Eq. \eqref{operator}, we have
\begin{align}\label{classoperator}
\widetilde C_{\gamma}(\mathbf{K}_S,\mathbf{K}_D,\omega_{0})
={}&\mathcal N 
\Big\{\big[1+2\sigma_R^2|\bm{\gamma}|^2
 -4\sigma_R^4(\bm{\gamma}\cdot\mathbf{K}_D)^2\big]H \notag\\
&-D_SH+\tfrac14D_S^2H\Big\}e^{-\sigma_R^2\mathbf{K}_D^2}.
\end{align}

For the incident pulse, we take $w^{(i)}(p, \nu)$ to factorize as
\begin{equation}
w^{(i)}(p,\nu)=S(p)\exp\Big[{-\frac{T_0^2\nu^2}{4}}\Big],
\label{sourceclass}
\end{equation}
where \(T_0\) represents the pulse duration and \(S(p)\geq0\) is the incident mean-frequency spectrum, chosen so that $w^{(i)}(p, \nu)$ is nonnegative definite \cite{Gori2007}. For Gaussian Schell-model pulses \cite{Ding2011,Paakkonen2002}, \(S(p)=W_0\exp[-(p-\omega_0)^2/\Omega_0^2]\) ($W_0>0$), with \(\Omega_0^2=T_0^{-2}+2T_c^{-2}\), where \(T_c\) is the coherence time.

Substituting Eqs. \eqref{classoperator} and \eqref{sourceclass} into Eq. \eqref{response}, we assume that the integrand is appreciable only at mean frequencies $p$ well above the effective difference-frequency bandwidth, so the lower integration limit can be extended to $-\infty$. Defining
\begin{align}
X_0&=\int_{-\infty}^{\infty} dpS(p)H\!\left(\frac{p}{c}\mathbf{d}\right),
\label{eq:X0}\\
X_1&=\int_{-\infty}^{\infty}dpS(p)
\Big[(1+2\sigma_R^2|\bm{\gamma}|^2)H-D_SH
\nonumber\\
&\hspace{5.6em}+\frac14D_S^2H\Big]_{\mathbf{K}_S=(p/c)\mathbf{d}},
\label{X1}
\end{align}
and using $\boldsymbol{\gamma}\cdot\mathbf{K}_D = (\boldsymbol{\gamma}\cdot\mathbf{d})\nu/c$, we arrive at
\begin{equation}
\mathcal R(\nu)=\mathcal N \exp\big[{-b_\nu\nu^2}\big]
\big(X_1-\alpha X_0\nu^2\big),
\label{nufactor}
\end{equation}
where $b_\nu=T_0^2/4+\sigma_R^2|\mathbf d|^2/c^2$ and \(\alpha=4\sigma_R^4g^2/c^2\), with \(g=\boldsymbol\gamma\cdot\mathbf d\). 

Inserting Eq. \eqref{nufactor} into Eq. \eqref{temporalresponse} and introducing $\xi = \tau/(2\sqrt{b_\nu})$, $\Pi = \alpha X_0 / (2 b_\nu X_1)$, and $\mathcal{I} = (\mathcal{N}/r^2)\sqrt{\pi/b_\nu}$, we integrate over $\nu$ to obtain the normalized temporal intensity
\begin{align}
\frac{I(\xi)}{\mathcal I X_1}
=\exp\big[{-\xi^2}\big]\big(1-\Pi+2\Pi\xi^2\big), \quad 0\le\Pi\le1.
\label{dimensionalprofile}
\end{align}
Equation \eqref{dimensionalprofile} shows that the temporal profile consists of a Gaussian background and a \(\Pi\)-dependent correction proportional to \(\exp[-\xi^2](2\xi^2-1)\). The correction is negative near the pulse center, vanishes at \(|\xi|=1/\sqrt{2}\), and becomes positive farther out, so increasing \(\Pi\) redistributes intensity from the center toward the two sides. Physically, $\Pi$ equals the fraction of the time-integrated scattered intensity carried by the positive quadratic reshaping term (Appendix A).

\begin{figure}[t]
\centering
\includegraphics[width=0.48\columnwidth]{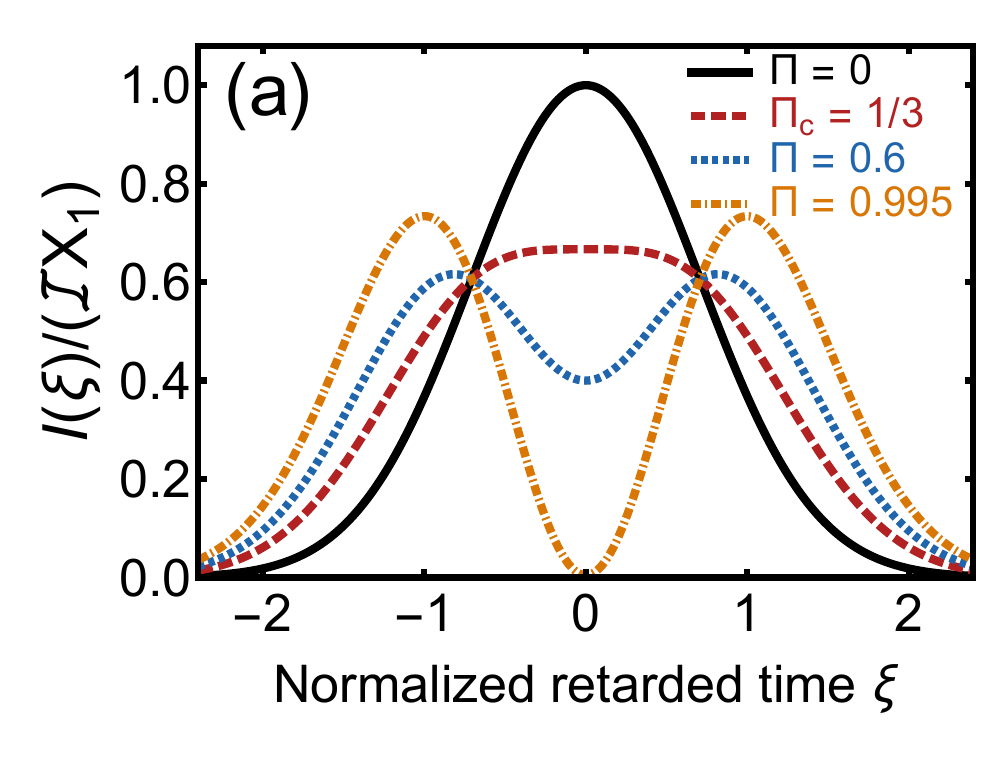}\hfill
\includegraphics[width=0.48\columnwidth]{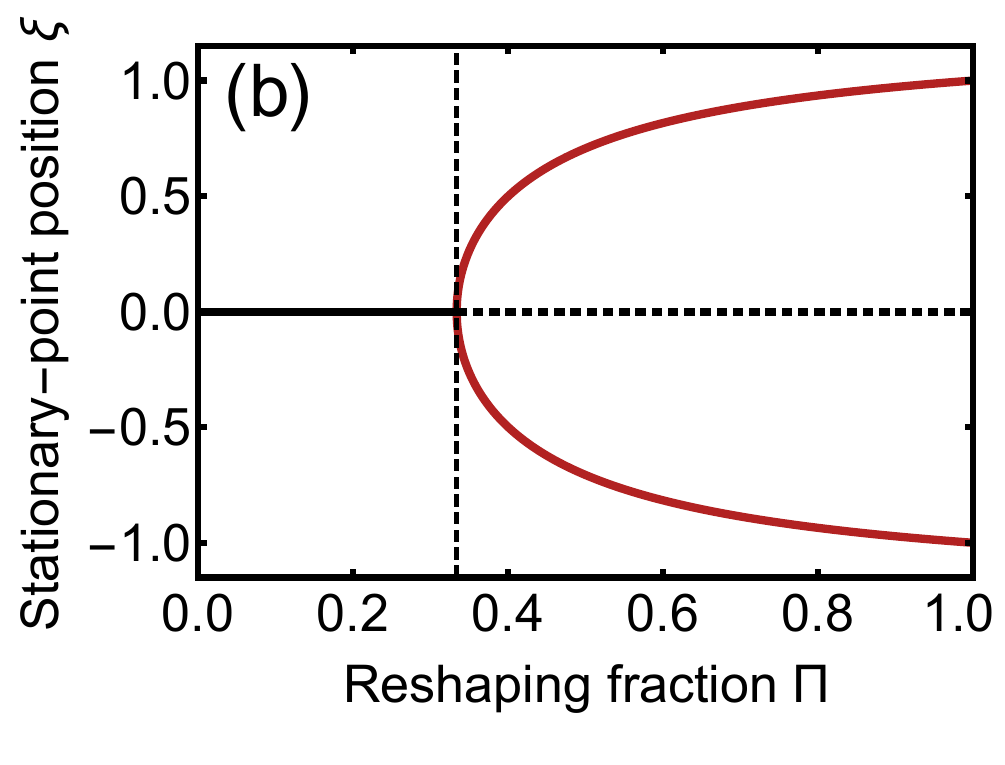}
\caption{Gaussian-quadratic temporal bifurcation. (a) Normalized scattered intensity profiles for $\Pi = 0$, $\Pi_c = 1/3$, $\Pi = 0.6$, and $\Pi = 0.995$. (b) Stationary-point positions $\xi$ vs $\Pi$. On the central line $\xi = 0$, the solid and dashed segments indicate maxima and minima, respectively; the solid off-center branches trace the two maxima emerging above $\Pi_c$ (vertical dashed line).}
\label{fig:bifurcation}
\end{figure}

The temporal bifurcation follows from differentiating Eq. (\ref{dimensionalprofile}) with respect to $\xi$, which yields $I'(\xi)/[\mathcal I X_1]=2\xi \exp[-\xi^2]\left(3\Pi-1-2\Pi\xi^2\right)$. The origin remains stationary for all \(\Pi\), with curvature
\begin{equation}
\frac{I''(0)}{\mathcal I X_1}=2(3\Pi-1),
\qquad \Pi_c=\frac13.
\label{curvature}
\end{equation}
For \(\Pi<\Pi_c\), the center is the single maximum. At \(\Pi=\Pi_c\), the reshaping correction cancels the central curvature of the Gaussian background, while a negative quartic term keeps $\xi = 0$ a local maximum (Appendix A). For \(\Pi>\Pi_c\), the center turns into a local minimum and two symmetric off-center maxima emerge at
\begin{equation}
\xi_\pm=\pm\sqrt{\frac{3\Pi-1}{2\Pi}},\qquad
\Delta \xi_{\rm split}=2\sqrt{\frac{3\Pi-1}{2\Pi}}.
\label{branches}
\end{equation}
Near threshold, these off-center branches open continuously as $\vert{}\xi_\pm\vert{} \propto (\Pi - \Pi_c)^{1/2}$. The Gaussian-quadratic class thus undergoes a temporal stationary-point bifurcation at $\Pi_c = 1/3$ (Fig. \ref{fig:bifurcation}), with the unmodulated Gaussian ($\boldsymbol{\gamma} = 0$) corresponding to $\Pi = 0$.

\subsection{Deterministic limit and directional control}
\begin{figure}[t]
\centering
\includegraphics[width=0.48\columnwidth]{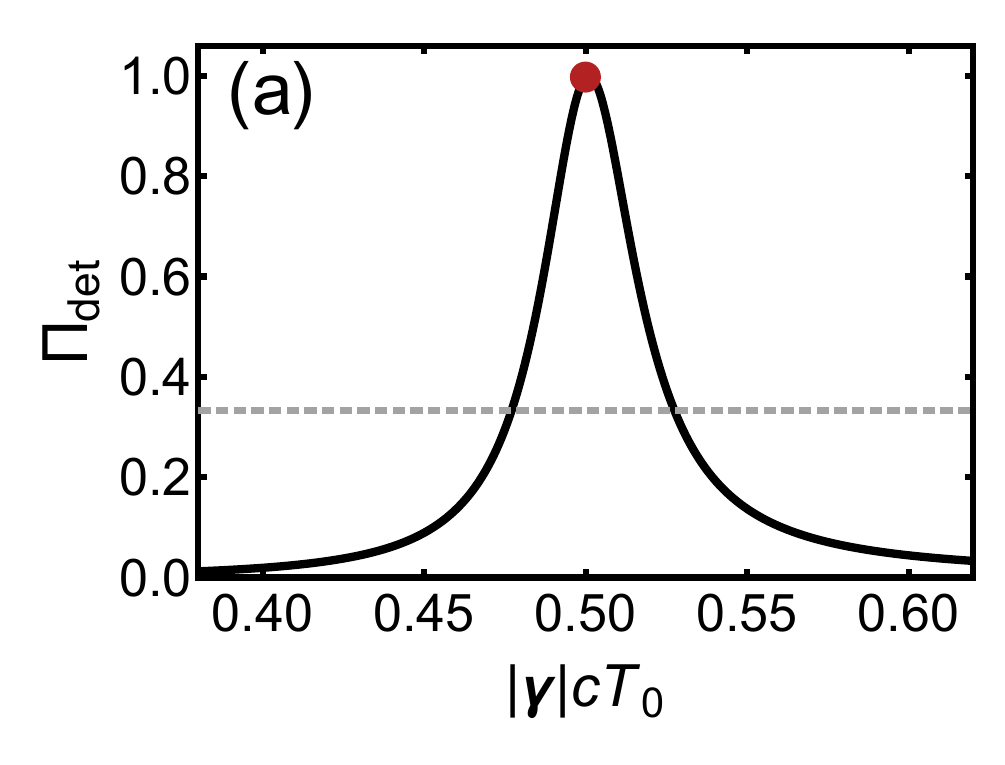}\hfill
\includegraphics[width=0.48\columnwidth]{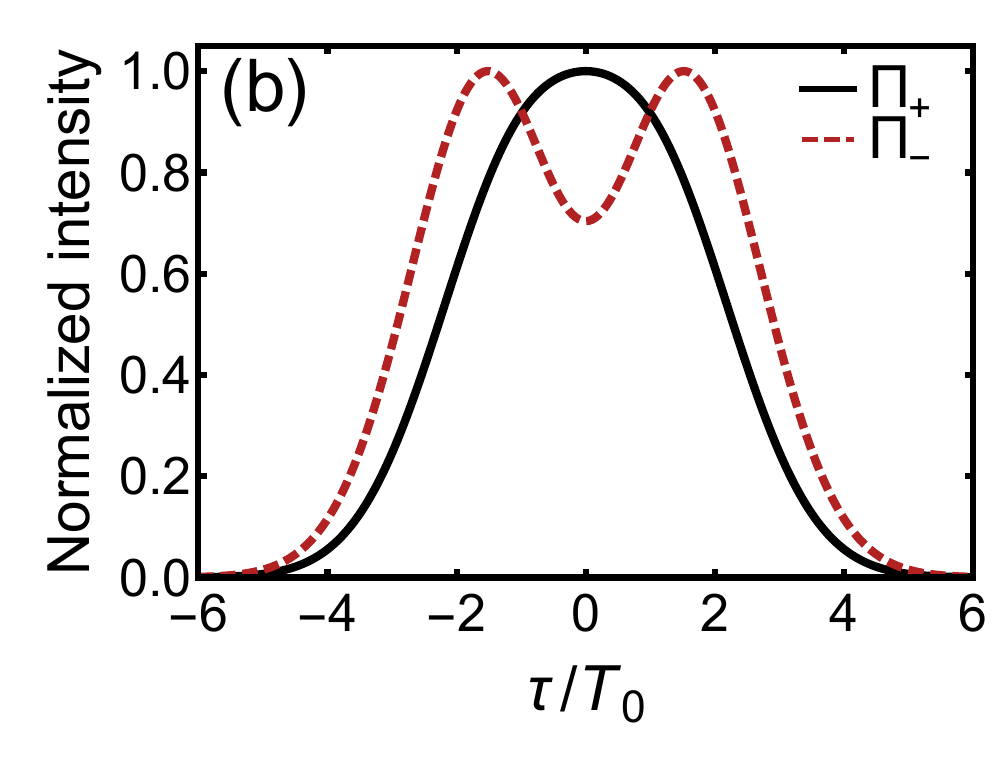}
\caption{Control of pulse splitting by modulation strength and direction. (a) \(\Pi_{\rm det}\) vs modulation strength for a fully coherent Gaussian pulse and a deterministic Gaussian scatterer, with \(\omega_0T_0=20\), \(R=\sigma_R/(cT_0)=0.6\), \(\theta=\arccos(\mathbf s_0\cdot\mathbf s)=4^\circ\), and \(\boldsymbol\gamma\) antiparallel to \(\mathbf d\). The dashed line marks \(\Pi_c=1/3\) and the red dot marks \(|\boldsymbol\gamma|cT_0=0.5\). (b) For a partially coherent pulse scattered by a Gaussian Schell-model medium, reversing \(\boldsymbol\gamma\) at fixed strength switches the peak-normalized temporal profile from a single peak (solid black, \(\Pi_+\simeq0.271\)) to two peaks (dashed red, \(\Pi_-\simeq0.570\)).}
\label{fig:realization}
\end{figure}

For a fully coherent Gaussian pulse (\(T_c\to\infty\)) with \(S(p)=W_0\exp[-T_0^2(p-\omega_0)^2]\) incident on a deterministic Gaussian scatterer (\(\mu_F=1\)), the normalized temporal intensity retains the form of Eq. \eqref{dimensionalprofile} with \(\Pi=\Pi_{\rm det}\), so the bifurcation threshold remains \(\Pi_c=1/3\). Appendix \ref{deterministic} gives an explicit expression for \(\Pi_{\rm det}\) and shows that tuning \(g=\boldsymbol\gamma\cdot\mathbf d\) allows \(\Pi_{\rm det}\) to reach unity in any nonforward direction. At the red dot in Fig. \ref{fig:realization}(a), \(|\boldsymbol\gamma|cT_0=0.5\) yields \(\Pi_{\rm det}\simeq0.997\) and a peak separation $\Delta t_{\mathrm{split}}/T_0 \simeq 2.01$ ($\Delta t_{\mathrm{split}} = 2\sqrt{b_\nu}\Delta\xi_{\mathrm{split}}$). Reversing $\boldsymbol{\gamma}$ at the same strength collapses the profile back to a single peak ($\Pi_{\mathrm{det}} \simeq 3.14 \times 10^{-4}$).

To analyze this directional switching, we compare opposite modulation vectors $+\boldsymbol{\gamma}$ and $-\boldsymbol{\gamma}$ at fixed $\vert{}\boldsymbol{\gamma}\vert{}$. For the reference orientation $+\boldsymbol{\gamma}$, we split Eq. \eqref{X1} into orientation-even and orientation-odd parts, $X_e$ and $X_{o}$ (Appendix C). Under reversal, $X_e$ and $\alpha$ are invariant whereas $X_o$ changes sign, yielding 
\begin{equation}
X_1^{(\pm)}=X_e\pm X_o,
\quad
\Pi_\pm=\frac{\alpha X_0}{2b_\nu(X_e\pm X_o)}.
\label{orientation}
\end{equation}
Consequently, $\Pi_+$ and $\Pi_-$ can straddle $\Pi_c = 1/3$ under the switching condition derived in Appendix C. For a Gaussian Schell-model pulse and Gaussian $\mu_F$, the parameter set in Sec. S1 of the Supplemental Material \cite{SupplementalMaterial} gives $\Pi_+ \simeq 0.271$ and $\Pi_- \simeq 0.570$, producing single- and double-peaked profiles at the same $\vert{}\boldsymbol{\gamma}\vert{}$; see Fig. \ref{fig:realization}(b).

\subsection{Beyond Gaussian separability}
In the Gaussian-quadratic class, the Fourier transform of the background correlation separates in $\mathbf{K}_S$ and $\mathbf{K}_D$. After integrating over $p$, the mean-momentum derivatives enter only the constant coefficient of the difference-frequency polynomial, whereas $-D_D^2$ supplies the quadratic correction. To examine how the same operator acts on a nonseparable background transform, we consider a fully coherent Gaussian pulse incident on a deterministic scatterer whose spherically symmetric background potential combines two Gaussian widths, $\sigma$ and $2\sigma$,
\begin{equation}
F_B(\mathbf r',\omega_0)
=F_0\left[
\eta\exp\Big[{-\frac{|\mathbf r'|^2}{2\sigma^2}}\Big]
+(1-\eta)\exp\Big[{-\frac{|\mathbf r'|^2}{8\sigma^2}}\Big]
\right],
\label{doublebackground}
\end{equation}
with $F_0 > 0$ and $0 \le \eta \le 1$, where the narrower Gaussian forms the core and the broader one provides a smooth radial tail. From $C_B(\mathbf{r}_1', \mathbf{r}_2', \omega_0) = F_B^*(\mathbf{r}_1', \omega_0) F_B(\mathbf{r}_2', \omega_0)$ and Eq. \eqref{operator_k12}, we have
\begin{equation}
\widetilde C_B(\mathbf K_S,\mathbf K_D,\omega_0)
=F_0^2(2\pi\sigma^2)^3\phi_\eta(u_+)\phi_\eta(u_-),
\label{doublebackgroundft}
\end{equation}
where $\phi_\eta(u)=\eta\exp(-u^2/2)+8(1-\eta)\exp(-2u^2)$ and $u_\pm=\sigma|\mathbf K_S\pm\mathbf K_D/2|$.

For simplicity, we align the $+x$ axis with a nonforward scattering vector ($\mathbf{d} = \vert{}\mathbf{d}\vert{}\hat{\mathbf{x}}$, $\mathbf{d} \neq 0$) and choose a collinear modulation $\boldsymbol{\gamma} = \gamma\hat{\mathbf{x}}$ with signed $\gamma$. Defining the dimensionless projections $x = \sigma\mathbf{K}_S\cdot\hat{\mathbf{x}}$ and $y = \sigma\mathbf{K}_D\cdot\hat{\mathbf{x}}$, the arguments in Eq. \eqref{doublebackgroundft} reduce to $\vert{}x \pm y/2\vert{}$. Since $\phi_\eta$ is even, we drop the absolute values and write $u_\pm = x \pm y/2$. For $0 < \eta < 1$, the two Gaussian widths couple $x$ and $y$, making $\tilde{C}_B$ nonseparable \cite{SupplementalMaterial}.

\begin{figure}[t]
\centering
\includegraphics[width=\columnwidth]{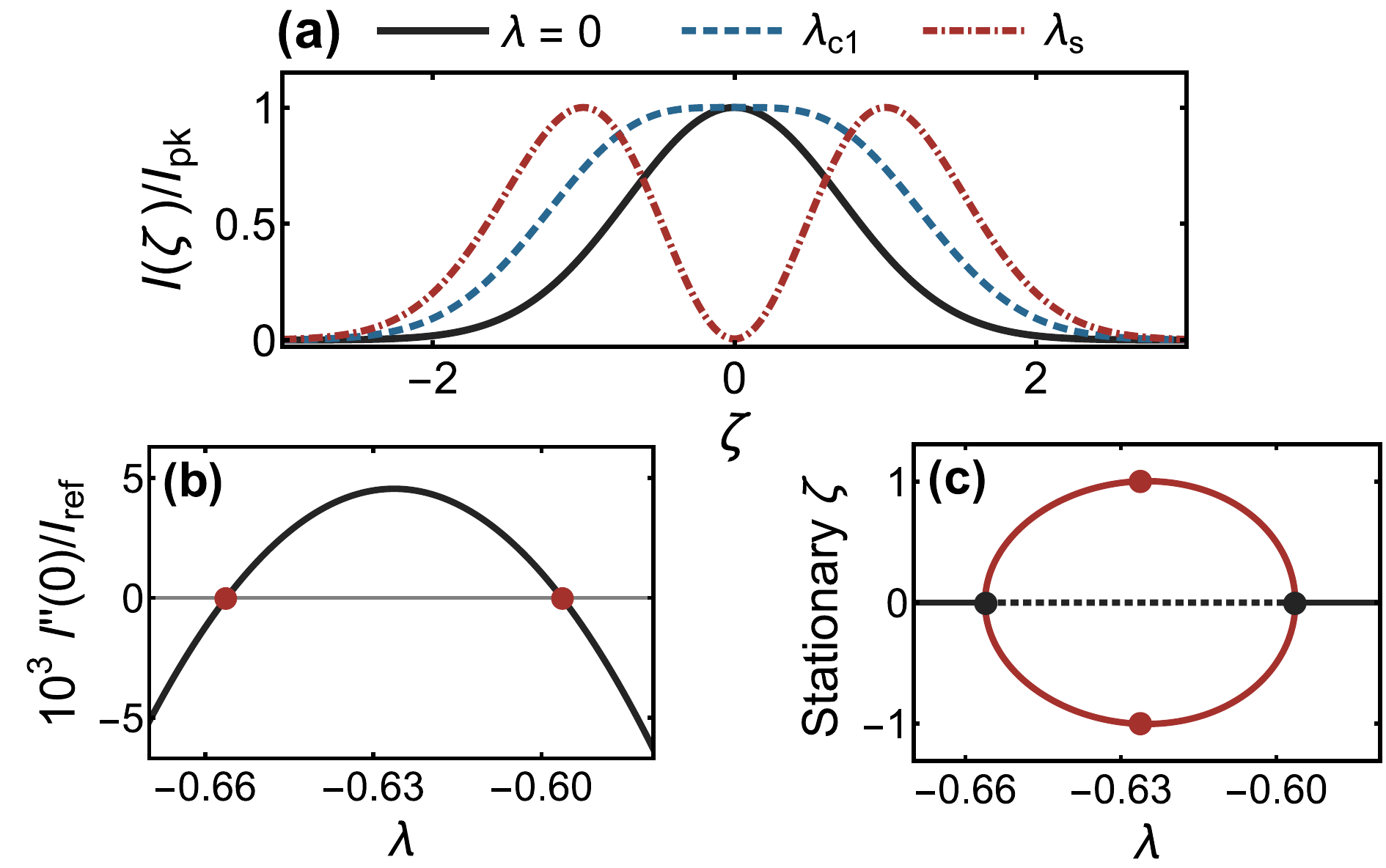}
\caption{Temporal bifurcation for the double-Gaussian medium. (a) Temporal intensity profiles at \(\lambda=0\), \(\lambda=\lambda_{c1}\), and \(\lambda=\lambda_s\), each normalized to its own peak \(I_{\rm pk}\). (b) Central curvature vs \(\lambda\), normalized to the unmodulated central intensity \(I_{\rm ref}\); red dots mark its two zeros. (c) Stationary positions \(\zeta\) vs \(\lambda\). The dashed and solid central branches represent minima and maxima, respectively, with black dots marking the branch endpoints. The red branches trace the two off-center maxima, with red dots at \(\lambda_s\).}
\label{fig:nongaussian}
\end{figure}

With \(\lambda=\gamma\sigma\), we have \(D_S=\lambda\partial_x\) and \(D_D=\lambda\partial_y\). By the chain rule, the operator in Eq. \eqref{operator} factorizes as $(1 - \lambda\partial_{u_+})(1 - \lambda\partial_{u_-})$, giving
\begin{equation}
\widetilde C_\gamma
=F_0^2(2\pi\sigma^2)^3 B_{\lambda,\eta}(u_+)B_{\lambda,\eta}(u_-),
\label{doubleoperator}
\end{equation}
where $B_{\lambda,\eta}(u)=\phi_\eta(u)-\lambda\phi_\eta'(u)$. From Eq. \eqref{doublebackgroundft}, we have $\partial_x \ln \tilde{C}_B = \phi_\eta'(u_+)/\phi_\eta(u_+) + \phi_\eta'(u_-)/\phi_\eta(u_-)$. For $0 < \eta < 1$, the nonlinearity of $\phi_\eta'/\phi_\eta$ prevents the $\pm y/2$ dependence from canceling \cite{SupplementalMaterial}, so the mean-momentum derivatives directly reshape the difference-frequency response.

For the fully coherent Gaussian pulse, we substitute Eq. \eqref{doubleoperator} into Eq. \eqref{response}. Under the assumption stated before Eq. \eqref{eq:X0}, we extend the lower limit of the $p$ integral to $-\infty$. Inserting $\mathcal R(\nu)$ into Eq. \eqref{temporalresponse}, we use $w_\pm=T_0(p\pm\nu/2)$ to factorize the double integral over the full $(w_+,w_-)$ plane. With $\chi=\sigma|\mathbf d|/(cT_0)$ and $\zeta=\tau/T_0$, the far-field temporal intensity becomes \cite{SupplementalMaterial}
\begin{equation}
I(\zeta)=\frac{W_0F_0^2(2\pi\sigma^2)^3}{r^2T_0^2}
|A_{\lambda,\eta}(\zeta)|^2,
\label{doubleintensity}
\end{equation}
where $A_{\lambda,\eta}(\zeta)=\int_{-\infty}^{\infty}dw\,\allowbreak\exp[{-(w-\omega_0T_0)^2/2}]B_{\lambda,\eta}(\chi w)\allowbreak\exp[{i(w-\omega_0T_0)\zeta}]$.

For \(\eta=88/89\), \(\omega_0T_0=20\), and \(\chi=0.08\), the splitting interval is centered at \(\lambda_{\rm s}\simeq-0.626\), where the temporal intensity exhibits two peaks at \(\zeta\simeq\pm1.00\), as shown in Fig. \ref{fig:nongaussian}(a). Reversing the modulation direction at fixed strength, from \(\lambda_{\rm s}\) to \(-\lambda_{\rm s}\), again restores a single-peaked profile. The central curvature \(I''(0)\) is positive between its two zeros, \(\lambda_{c1}\simeq-0.656\) and \(\lambda_{c2}\simeq-0.596\); see Fig. \ref{fig:nongaussian}(b). At both thresholds, the fourth derivative \(I^{(4)}(0)\) is negative. As $\lambda$ increases across $\lambda_{c1}$, the central maximum turns into a minimum and two symmetric off-center maxima emerge, before coalescing back into a single central maximum at $\lambda_{c2}$, as plotted in Fig. \ref{fig:nongaussian}(c).

The curvature reversal described above arises from a near cancellation between a positive contribution generated by the mean-momentum derivatives and a negative combined contribution from the unmodulated background and $-D_D^2$. Within $(\lambda_{c1}, \lambda_{c2})$, the positive mean-momentum contribution slightly outweighs the negative combined term, yielding a small positive curvature that vanishes at both thresholds (see Sec. S2 and Fig. S1 of the Supplemental Material \cite{SupplementalMaterial}).

\section{Conclusions}
We have established a momentum-space operator framework for far-field temporal pulse bifurcation under spatially linear non-Hermitian modulation within the first-order Born approximation. Regardless of the background potential, the modulation acts through the second-order operator in Eq. \eqref{operator} to link spatial gradients to the difference-frequency response. In the Gaussian-quadratic class, $-D_D^2$ generates the quadratic difference-frequency reshaping while the mean-momentum derivatives enter only the integrated weight $X_1$, yielding the threshold $\Pi_c=1/3$, even in the fully coherent, deterministic-scatterer limit. The reversal-odd term $X_o$ in $X_1$ further enables peak-count switching upon inverting $\boldsymbol{\gamma}$. In the double-Gaussian scatterer, where the background correlation transform couples mean and difference momenta, the mean-momentum derivatives directly reshape the difference-frequency response and drive the central curvature reversal, confirming that both bifurcation and directional switching persist beyond momentum separability.

The same operator framework also applies to radiation from optical, acoustic, and other scalar sources, for which the radiated field obeys the inhomogeneous Helmholtz equation, \((\nabla^2+k^2)U(\mathbf r,\omega)=-4\pi q(\mathbf r,\omega)\) \cite{Mandel1995,Wolf2007}, where $q(\mathbf r,\omega)$ denotes the source distribution. Within the first-order Born approximation, scattering on a static, linear medium is equivalent to radiation from an effective source distribution \(q(\mathbf r,\omega)=F(\mathbf r,\omega)U^{(i)}(\mathbf r,\omega)\) \cite{Mandel1995,Wolf2007,Olga2020}, so spatially linear non-Hermitian modulation of the scattering potential corresponds to the same modulation of the source distribution. For 2D or 3D radiation sources, the two-frequency spectral density of the far-zone field is determined, apart from the propagation and geometrical factors, by the 4D or 6D spatial Fourier transform of the source correlation, evaluated at the two spatial-frequency vectors associated with the observation direction. Under the same spatial modulation, the second-order differential operator in Eq. \eqref{operator} acts on the spatial Fourier transform of the unmodulated source correlation with respect to the mean and difference spatial-frequency vectors, producing a temporal bifurcation whenever the reshaped difference-frequency response alters the number or type of stationary points of $I(\tau)$. This framework provides a unified basis for designing and analyzing modulation-controlled temporal waveforms across scattering and radiation systems.

\begin{acknowledgments}
This work was supported by the National Natural Science Foundation of China (Grant No.~12204385) and the Natural Science Foundation of Sichuan Province (Grant No.~2025ZNSFSC0078). 
\end{acknowledgments}

\section*{End Matter}
\appendix

\refstepcounter{section}\label{energy}
\section*{Appendix \thesection. Integrated-intensity interpretation of the reshaping fraction}
Here we establish the integrated-intensity interpretation of $\Pi$, determine its physical range, and examine the temporal profile at the critical threshold. We rewrite Eq. \eqref{dimensionalprofile} to separate the Gaussian background from the reshaping correction, which gives
\begin{equation}
 I(\xi)=\mathcal I X_1\exp(-\xi^2)
 \big[1+\Pi(2\xi^2-1)\big].
 \label{app-profile}
\end{equation}
We now decompose $I = I_0 + I_q - I_-$ into the background term, the positive quadratic reshaping term, and the negative central Gaussian correction:
\begin{equation}
\begin{aligned}
I_0(\xi)&=\mathcal I X_1e^{-\xi^2},\\
I_q(\xi)&=2\mathcal I X_1\Pi\xi^2e^{-\xi^2},\\
I_-(\xi)&=\mathcal I X_1\Pi e^{-\xi^2}.
\end{aligned}
\label{app-components}
\end{equation}

Using $d\tau = 2\sqrt{b_\nu}\,d\xi$ together with the Gaussian integrals \cite{GradshteynRyzhik2014}
\begin{equation}
\begin{aligned}
\int_{-\infty}^{\infty}e^{-\xi^2}\,d\xi&=\sqrt{\pi},\quad
\int_{-\infty}^{\infty}\xi^2e^{-\xi^2}\,d\xi=\frac{\sqrt{\pi}}{2},
\end{aligned}
\label{app-gaussian-integrals}
\end{equation}
the time-integrated intensity of the positive quadratic term is
\begin{equation}
 E_q=2\sqrt{\pi b_\nu}\,\mathcal I X_1\Pi
    =2\sqrt{\pi b_\nu}\,\mathcal I
      \frac{\alpha X_0}{2b_\nu}.
 \label{app-Eq}
\end{equation}
The negative Gaussian correction carries the same integrated magnitude, $E_- = 2\sqrt{\pi b_\nu}\,\mathcal{I} X_1 \Pi = E_q$, so the two $\Pi$-dependent terms cancel upon integration. The total time-integrated scattered intensity is therefore
\begin{equation}
 E_s=\int_{-\infty}^{\infty}I(\tau)\,d\tau
     =2\sqrt{\pi b_\nu}\,\mathcal I X_1,
 \qquad
 \Pi=\frac{E_q}{E_s}.
 \label{app-Es}
\end{equation}
Both $E_q$ and $E_s$ can depend on modulation, but their ratio is precisely $\Pi$. For \(E_s>0\), Eq. \eqref{app-Es} gives \(X_1>0\). Since $S(p)\geq0$, $H(\mathbf K_S)\geq0$, and $\alpha\geq0$, the definition of $\Pi$ yields $\Pi\geq0$. The nonnegative central intensity, $I(0)=\mathcal I X_1(1-\Pi)\geq0$, further shows $\Pi\leq1$. Thus the physical range is $0\leq\Pi\leq1$.

At the critical value $\Pi = \Pi_c = 1/3$, substituting into Eq. \eqref{app-profile} gives $I(\xi)/(\mathcal{I} X_1) = (2/3)(1 + \xi^2) e^{-\xi^2}$. Expanding the exponential about $\xi = 0$ yields
\begin{equation}
\begin{aligned}
\frac{I(\xi)}{\mathcal I X_1}
&=\frac23(1+\xi^2)
\left(1-\xi^2+\frac{\xi^4}{2}+O(\xi^6)\right)\\
&=\frac23-\frac{\xi^4}{3}+O(\xi^6),
\qquad \Pi=\Pi_c.
\end{aligned}
\label{app-critical-expansion}
\end{equation}
Because the leading nonconstant term is negative and quartic, the origin remains a local maximum at threshold despite its vanishing curvature.

\refstepcounter{section}\label{deterministic}
\section*{Appendix \thesection. Fully coherent deterministic-scatterer limit}
In this appendix, we derive the reshaping fraction for a fully coherent Gaussian pulse scattered by a deterministic Gaussian medium. To see this, we take
\begin{equation}
\begin{aligned}
\mu_F(\mathbf r'_1-\mathbf r'_2)&=1,\\
S(p)&=W_0\exp[-T_0^2(p-\omega_0)^2],
\qquad W_0>0.
\end{aligned}
\label{app-det-model}
\end{equation} 
The corresponding mean-momentum factor is $H(\mathbf K_S)=H(0)\exp(-4\sigma_R^2\mathbf{K}^2_S)$, and applying the operator in Eq. \eqref{X1} yields
\begin{equation}
\left(1+2\sigma_R^2|\boldsymbol\gamma|^2
-D_S+\frac14D_S^2\right)H
=H\big(1+4\sigma_R^2
\boldsymbol\gamma\cdot\mathbf K_S\big)^2.
\label{app-det-operator}
\end{equation}

To evaluate $X_1/X_0$, we introduce the dimensionless variables $R = \sigma_R/(cT_0)$ and $u = pT_0$, together with
\begin{equation}
\begin{aligned}
 A=1+4R^2|\mathbf d|^2,\quad h=\frac{\omega_0 T_0}{A}, \quad \beta=4R^2cT_0g .
\end{aligned}
\label{app-det-scales}
\end{equation}
Using the relation \(\mathbf K_S=(p/c)\mathbf d\), the product of $S(p)$ and $H\left[(p/c)\mathbf d\right]$ can be arranged into a Gaussian in \(u\). We now complete the square in its exponent, i.e.,
\begin{equation}
\begin{aligned}
&-(u-\omega_0T_0)^2-4R^2|\mathbf d|^2u^2\\
&\qquad=-A(u-h)^2
-\frac{4R^2|\mathbf d|^2(\omega_0T_0)^2}{A}.
\end{aligned}
\label{app-det-square}
\end{equation}
The constant term in the exponent gives a common factor that cancels in \(X_1/X_0\). Since \(b_\nu=AT_0^2/4\), the Gaussian envelopes in \(u\) and \(\nu T_0/2\) have the same standard deviation \(1/\sqrt{2A}\) and are centered at \(h\) and zero, respectively. Thus, over the effective difference-frequency bandwidth, the lower integration limit \(u=|\nu|T_0/2\) lies many standard deviations below the Gaussian center \(h\) and can therefore be extended to \(-\infty\) provided that
\begin{equation}
\sqrt{2A}\,h\gg1,
\qquad\text{equivalently}\qquad
\frac{\omega_0T_0}{\sqrt A}\gg1.
\label{app-det-frequency-condition}
\end{equation}
Evaluating \(X_1/X_0\) with the normalized Gaussian weight
\begin{equation}
P(u)=\sqrt{\frac{A}{\pi}}\exp[-A(u-h)^2],
\label{eq:app-det-weight}
\end{equation}
whose first two moments are
\begin{equation}
\langle u\rangle=h,\qquad
\langle u^2\rangle=h^2+\frac{1}{2A},
\label{app-det-moments}
\end{equation}
converts the factor $(1 + 4\sigma_R^2\boldsymbol{\gamma}\cdot\mathbf{K}_S)^2 = (1 + \beta u)^2$ into
\begin{equation}
 \frac{X_1}{X_0}
 =(1+\beta h)^2+\frac{\beta^2}{2A}.
 \label{app-det-moment}
\end{equation}
Substituting $b_\nu = A T_0^2/4$ and $\alpha = \beta^2 T_0^2/4$ into $\Pi = \alpha X_0/(2b_\nu X_1)$ yields
\begin{equation}
\Pi_{\rm det}
=\frac{\beta^2}{\beta^2+2A(1+\beta h)^2}\leq1.
\label{eq:app-det-bound}
\end{equation}
For \(\beta=0\), including forward scattering and \(\boldsymbol\gamma\perp\mathbf d\), \(\Pi_{\rm det}=0\). For \(\mathbf d\ne0\), choosing the modulation projection so that \(\beta=-1/h\) gives \(\Pi_{\rm det}^{\max}=1\).

\refstepcounter{section}\label{reversal}
\section*{Appendix \thesection. Even and odd contributions under modulation reversal}
Here, we derive the directional switching condition by examining how Eq. \eqref{X1} transforms under reversal of the modulation direction at fixed strength. Under \(\boldsymbol\gamma\rightarrow-\boldsymbol\gamma\), $D_S$ changes sign, whereas $D_S^2$ and $|\boldsymbol\gamma|^2$ remain unchanged. Therefore, the terms $(1+2\sigma_R^2|\boldsymbol\gamma|^2)H$ and $D_S^2H/4$ in Eq. (\ref{X1}) are even under reversal, whereas $-D_SH$ is odd because $D_S=\boldsymbol\gamma\cdot\nabla_{\mathbf K_S}$. Thus, for the reference orientation $+\boldsymbol\gamma$, we decompose Eq. \eqref{X1} into the following two parts
\begin{align}
X_e&=\int_{-\infty}^{\infty}dp\,S(p)
\Big[(1+2\sigma_R^2|\boldsymbol\gamma|^2)H
\nonumber\\
&\qquad\qquad+\frac14D_S^2H\Big]_{\mathbf K_S=(p/c)\mathbf d},
\nonumber\\
X_o&=-\int_{-\infty}^{\infty}dp\,S(p)
\left[D_SH\right]_{\mathbf K_S=(p/c)\mathbf d}.
\label{XeXo}
\end{align}
Here $X_e$ and $X_o$ denote, respectively, the even and odd contributions for the reference direction $+\boldsymbol\gamma$. Reversing the modulation gives $X_1^{(+)}=X_e+X_o$ and $X_1^{(-)}=X_e-X_o$, where the superscripts $+$ and $-$ refer to $+\boldsymbol\gamma$ and $-\boldsymbol\gamma$, respectively.

Meanwhile, $X_0$ is unchanged because it contains no modulation derivative, and $\alpha$ is invariant because it depends on $\boldsymbol\gamma\cdot\mathbf d$ only through its square. Thus the numerator of $\Pi$ is the same for both orientations. For convenience, we define $Q=\alpha X_0/(2b_\nu)$, and the $\Pi_\pm$ in Eq. \eqref{orientation} can be rewritten as
\begin{equation}
\Pi_\pm=\frac{Q}{X_e\pm X_o},
\label{app-Pipm}
\end{equation}
where the signs again correspond to the modulation directions $\pm\boldsymbol\gamma$.

For \(\Pi_\pm\) to be well defined, the time-integrated scattered intensity must be positive for both modulation directions. By Eq. \eqref{app-Es}, this is equivalent to \(X_e+X_o>0\) and \(X_e-X_o>0\), or equivalently $X_e > \vert{}X_o\vert{}$. The positions of $\Pi_\pm$ relative to the critical value $\Pi_c=1/3$ are then determined by
\begin{equation}
\Pi_\pm-\frac13
=\frac{3Q-(X_e\pm X_o)}{3(X_e\pm X_o)}.
\label{app-Pidev}
\end{equation}
When neither orientation is at threshold, reversing the modulation direction switches between single- and double-peaked profiles if and only if
\begin{equation}
 (X_e+X_o-3Q)(X_e-X_o-3Q)<0 .
 \label{app-switch}
\end{equation}
The product in Eq. \eqref{app-switch} is $(X_e-3Q)^2-X_o^2$, so the switching condition can also be written as
\begin{equation}
|X_e-3Q|<|X_o|.
\label{eq:app-switch-abs}
\end{equation}

Together with $X_e > \vert{}X_o\vert{}$, Eq. \eqref{eq:app-switch-abs} guarantees $X_e^2 - X_o^2 > 0$ and $3Q > X_e - \vert{}X_o\vert{} > 0$ (hence $Q > 0$), so the sign of $X_o$ determines which orientation produces the double-peaked profile. Indeed,
\begin{equation}
\Pi_--\Pi_+
=\frac{2QX_o}{X_e^2-X_o^2}.
\label{app-Pidiff}
\end{equation}
Thus, the double-peaked profile occurs for $-\boldsymbol\gamma$ when $X_o>0$ and for $+\boldsymbol\gamma$ when $X_o<0$. Equality in Eq. \eqref{app-switch} places at least one orientation at the critical point.


\begin{thebibliography}{99}
\bibitem{ref}
We restrict the modulation and the overall background-potential strength so that the modulated potential \(F_\gamma\) remains in the weak-scattering regime required by the first-order Born approximation.
\end{thebibliography}
\end{document}